\documentclass[journal]{IEEEtran}
\usepackage{amsmath,amssymb,bm,comment}
\usepackage{booktabs,cite,balance}
\usepackage{graphicx}
\graphicspath{{figures_bg2/}}
\usepackage[hidelinks]{hyperref}
\hypersetup{
	pdftitle={Performance Analysis of LDPC-Coded AFDM and OFDM via Max-Log LLR Distributions},
	pdfsubject={Max-log soft detection and density evolution}
}
\newcommand{\A}{\mathrm{A}}
\newcommand{\OFD}{\mathrm{O}}
\newcommand{\E}{\mathbb{E}}
\newcommand{\Real}{\operatorname{Re}}
\newcommand{\Normal}{\mathcal{N}}
\newcommand{\CNormal}{\mathcal{CN}}

\newcommand{\norm}[1]{\lVert#1\rVert}

\begin{document}
	\title{Performance Analysis for LDPC-Coded Communication Systems: When is AFDM better than OFDM?}
	\author{Shuntian~Tang, Zesong~Fei,~\IEEEmembership{Senior~Member,~IEEE}, Xinyi~Wang,~\IEEEmembership{Member,~IEEE}%
		\thanks{Shuntian Tang, Zesong Fei, and Xinyi Wang are with the School of Information and Electronics, Beijing Institute of Technology, Beijing 100081, China (E-mail:	tst491961069@163.com, feizesong@bit.edu.cn, wangxinyi@bit.edu.cn).}}
	
	\maketitle
	
	\begin{abstract}
		
		Although affine frequency division multiplexing (AFDM)
		can outperform orthogonal frequency division multiplexing
		(OFDM) in uncoded systems over doubly dispersive channels,
		the conditions under which such advantages persist in
		channel-coded systems remain insufficiently understood.
		This paper develops a distribution-based framework
		for evaluating low-density parity-check (LDPC)-coded
		AFDM and OFDM using binary phase-shift keying
		and max-log soft-output detection.
		By orthogonally decomposing the received observation,
		we derive an exact conditional Gaussian representation
		of the signed log-likelihood ratio (LLR) and characterize
		its marginal Gaussian-mixture distribution in terms
		of the real channel Gram matrix.
		Under long-codeword and random-interleaving assumptions,
		the resulting LLR distribution is incorporated into
		density evolution to predict the coded bit error rate
		(BER) and signal-to-noise ratio (SNR) thresholds.
		A threshold attribution method further quantifies the
		contributions of the detection error probability and
		the conditional reliability distributions of correct
		and incorrect decisions.
		Simulation results validate the accuracy of the proposed
		framework in predicting both detector LLR distributions
		and relative coded performance.
		For the considered channels, AFDM becomes increasingly
		favorable at higher coding rates, whereas OFDM can
		outperform AFDM at lower coding rates under certain
		propagation conditions.
		The results further reveal that variations in the Doppler
		shift can reverse the waveform ordering, highlighting
		the importance of jointly analyzing waveform modulation,
		symbol detection, and channel decoding.
	\end{abstract}
	
	
	\section{Introduction}
	\IEEEPARstart{H}{igh}-mobility communication scenarios, including vehicular networks, unmanned aerial vehicles, and satellite communications, pose considerable challenges to reliable data transmission due to the simultaneous presence of delay and Doppler spreads. In conventional orthogonal frequency division multiplexing (OFDM) systems, channel variations destroy subcarrier orthogonality and introduce inter-carrier interference. These challenges have motivated the development of waveform candidates, such as orthogonal time frequency space (OTFS) modulation~\cite{hadani2017otfs} and affine frequency division multiplexing (AFDM)~\cite{bemani2023afdm}. Based on the discrete affine Fourier transform, AFDM employs two tunable chirp parameters to adapt the effective channel representation to the underlying propagation environment, enabling full multipath diversity under appropriate parameter configurations~\cite{bemani2023afdm,yin2025overview}.
	
	Considerable efforts have been devoted to exploiting the potential of AFDM in various aspects of wireless communications. For channel acquisition, the delay-Doppler structure of AFDM has been exploited to reduce pilot and guard overhead in sparse time-varying channels~\cite{benzine2023sparse,tang2020slp}, while superimposed pilots and basis expansion models have been investigated to improve spectral efficiency and accommodate fractional Doppler shifts, respectively~\cite{zheng2025pilots,wu2026bem}. For signal detection, low-complexity equalization and message-passing algorithms have been developed by exploiting the structure and sparsity of the effective channel matrix~\cite{bemani2022equalization,wu2024mp,tang2026data}. AFDM has also been extended to index modulation and sparse code multiple access to enhance spectral efficiency and support massive connectivity~\cite{tao2025index,luo2024scma}. Beyond communication, its chirp structure has motivated integrated sensing and communication schemes and investigations of the delay-Doppler ambiguity characteristics~\cite{bemani2024isac,yin2026ambiguity}.
	
	In practical communication systems, however, waveform performance must be evaluated in conjunction with channel coding. The error performance of coded AFDM has been investigated through pairwise error probability (PEP) analysis, revealing a tradeoff between diversity gain and coding gain~\cite{yin2023coded}. Iterative detection and decoding have also been studied in AFDM-based systems. For example, coded AFDM with sparse code multiple access has been investigated using iterative receivers and low-density parity-check (LDPC) coding~\cite{luo2024scma}. A comparative study of coded AFDM, OFDM, and OTFS has employed iterative soft minimum mean square error detection and extrinsic information transfer (EXIT) analysis to examine decoding convergence under convolutional coding~\cite{hawkins2025softmmse}. More recently, reliability-aware interleaving has been investigated for LDPC-coded AFDM systems to mitigate residual pilot interference~\cite{huang2026interleaving}. These studies highlight the importance of the interaction between waveform-dependent detection and channel decoding, complementing earlier research on coded modulation and soft bit metrics~\cite{caire1998bicm,martinez2009bicm}.
	
	Given the demonstrated advantages of AFDM in uncoded systems over doubly dispersive channels, one may naturally
	expect these advantages to persist in channel-coded systems.
	However, whether and under what conditions AFDM outperforms
	OFDM in coded systems remains insufficiently understood.
	Therefore, an important question arises: How do the
	soft-information statistics induced by waveform modulation
	and channel propagation translate into the performance
	of a common channel decoder?
	In particular, PEP and uncoded bit error rate (BER)
	analyses characterize aspects of detection performance
	but do not determine the statistical
	reliability of the soft information delivered to the decoder.
	Even when the same detector based on maximum likelihood
	(ML) is employed, a waveform with fewer detection errors
	may produce a larger proportion of highly confident
	erroneous log-likelihood ratios (LLRs).
	Since these erroneous messages interact with reliable
	and unreliable correct decisions during iterative channel
	decoding, a smaller uncoded BER does not imply a smaller
	coded BER.
	This motivates the distribution-level characterization of
	detector outputs and their subsequent evolution in the decoder.
	
	Density evolution (DE) provides a natural analytical tool for addressing this problem. By tracking the probability distributions of messages exchanged on a locally tree-like graph, DE characterizes the asymptotic performance of LDPC ensembles under message-passing decoding~\cite{kschischang2001factor,richardson2001capacity,richardson2001design}. DE has also been applied to fading channels and extended to asymmetric memoryless channels~\cite{hou2001rayleigh,wang2005asymmetric}, while finite-length scaling analyses have addressed deviations from asymptotic decoding behavior~\cite{amraoui2009finite}. Gaussian approximations and EXIT-based methods have also been developed to simplify the analysis and design of LDPC-coded modulation systems~\cite{chung2001gaussian,tenbrink2004design}. In particular, DE with Gaussian-mixture approximations has been employed to analyze and optimize LDPC-coded multiple-input multiple-output OFDM systems~\cite{lu2004mimoofdm}. Nevertheless, the application of DE to a joint symbol detector requires a suitable characterization of its output LLR distribution and an explicit treatment of the statistical dependencies within a modulation block. 
	
	Motivated by these considerations, this paper develops a unified distribution-based framework for evaluating LDPC-coded AFDM and OFDM. To isolate the interplay between modulation and channel decoding from losses caused by suboptimal symbol searches, we consider binary phase-shift keying (BPSK), perfect channel state information (CSI), and common max-log soft-output detection with exact bit-constrained searches~\cite{studer2008sphere}. The analysis focuses on the long-codeword regime with random interleaving and a common belief-propagation (BP) decoder. The main contributions are summarized as follows:
	
	\begin{itemize}
		\item We derive an exact Gaussian-mixture representation of the signed max-log LLR distribution by orthogonally decomposing the received observation. We establish that, for a given signal-to-noise ratio (SNR) and BPSK input law, the real channel Gram matrices capture the dependence of the detector-output statistics on waveform modulation and channel propagation. A fast Fourier transform (FFT)-based procedure is further developed to accelerate the numerical evaluation of large Gaussian mixtures.
		\item We establish a distribution-based coded performance analysis by incorporating the derived LLR distribution into LDPC DE. Under random interleaving and long-codeword assumptions, the signed detector-output LLRs within a fixed-depth computation tree can be treated as asymptotically independent, conditioned on the channel trajectory. The resulting analysis predicts the coded BER and the SNR required to achieve a prescribed BER within a given decoding iteration budget, thereby enabling a systematic comparison of AFDM and OFDM across coding rates and channel conditions.
		\item We develop an LLR-distribution-based threshold attribution method inspired by the Shapley value~\cite{shapley1953value}. By constructing hybrid detector-output distributions and evaluating their decoding thresholds, the proposed method quantifies the contributions of the detection error probability and the conditional reliability distributions of correct and incorrect decisions, accounting for interactions among these components. Numerical results validate the distribution and relative threshold predictions against independent detector and end-to-end Monte Carlo (MC) simulations, respectively, and reveal how variations in coding rate and Doppler shift can change the relative performance of the two waveforms.
	\end{itemize}
	
	The remainder of this paper is organized as follows. Section~\ref{sec:system} presents the system model and receiver. Section~\ref{sec:distribution} derives the detector-output LLR distribution and examines its dependence on the waveform and propagation channel. Section~\ref{sec:prediction} develops the distribution-based coded performance analysis and threshold attribution method. Section~\ref{sec:results} presents the numerical results, followed by the conclusion in Section~\ref{sec:conclusion}.

	\emph{Notation.} Boldface lowercase letters denote vectors,
	and boldface uppercase letters denote matrices. We write
	$[\mathbf A]_{i,j}$ or $[\mathbf A]_{ij}$ for the entry in
	row $i$ and column $j$ of $\mathbf A$.
	The superscripts $(\cdot)^*$, $(\cdot)^T$, and $(\cdot)^H$
	denote complex conjugation, transpose, and Hermitian
	transpose, respectively. We use $\mathbf I_n$ for the
	$n\times n$ identity matrix and $\bm 0$ for the zero vector.
	The operator $\operatorname{diag}(\cdot)$ forms a diagonal
	matrix from the specified entries. Both $\norm{\cdot}$ and
	$\norm{\cdot}_2$ denote the Euclidean norm.
	The symbols $\mathbb Z$, $\mathbb R$, and $\mathbb C$ denote
	the integers, real numbers, and complex numbers, respectively.
	We write $\mathrm{j}=\sqrt{-1}$ and use $\Re\{\cdot\}$ and
	$\Im\{\cdot\}$ for the real and imaginary parts.
	The floor and ceiling functions are denoted by
	$\lfloor\cdot\rfloor$ and $\lceil\cdot\rceil$, respectively.
	We use $\Pr(\cdot)$, $\E[\cdot]$, and $\operatorname{Var}(\cdot)$
	for probability, expectation, and variance.
	A real Gaussian variable with mean $m$ and variance $\sigma^2$
	has distribution $\Normal(m,\sigma^2)$. For vectors with mean
	$\bm\mu$ and covariance $\bm\Sigma$, $\Normal(\bm\mu,\bm\Sigma)$
	and $\CNormal(\bm\mu,\bm\Sigma)$ denote the real and proper
	complex Gaussian distributions, respectively.
	A positive bit LLR favors bit~$0$, whereas a positive signed
	LLR indicates a correct hard decision.
	
	\section{Signal and Receiver Model}
	\label{sec:system}
	
	\subsection{Waveforms and Effective Channel}
	In our study, an LDPC codeword is randomly interleaved and
	combined modulo two with a known independent Bernoulli-\(1/2\)
	mask. To facilitate theoretical analysis, BPSK is adopted, whereby the resulting bits \(b_m\)
	are mapped to \(x_m=1-2b_m\) and grouped into length-\(N\)
	BPSK vectors \(\mathbf x\) with normalized symbol energy
	\(E_{\mathrm{s}}=1\). Let \(w\in\{\OFD,\A\}\) denote the waveform
	type, corresponding to OFDM and AFDM, respectively. The
	transmitted useful symbol is given by
	\(\mathbf s=\mathbf F_w\mathbf x\in\mathbb C^N\), where the
	unitary modulation matrix \(\mathbf F_w\) has entries
	\begin{equation}
		[\mathbf F_w]_{n,m}=\frac{1}{\sqrt{N}}
		e^{\mathrm{j}2\pi(nm/N+c_{1,w}n^2+c_{2,w}m^2)},
		\quad 0\leq n,m<N,
		\label{eq:modulation}
	\end{equation}
	with \((c_{1,\OFD},c_{2,\OFD})=(0,0)\) for OFDM and
	the affine Fourier modulation parameters
	\((c_{1,\A},c_{2,\A})\) for AFDM~\cite{bemani2023afdm}.
	
	To focus on the intrinsic interplay between waveform-dependent
	detection and channel decoding while mitigating finite-codeword-length
	effects, we consider the long-codeword regime, where each codeword
	spans \(K_{\mathrm{s}}=n_c/N\) consecutive modulation symbols and 
	\(n_c\) is the codeword length. Accordingly,
	the transmitted useful block is represented by
	\(\mathbf S=[\mathbf s_0,\ldots,\mathbf s_{K_{\mathrm{s}}-1}]
	\in\mathbb C^{N\times K_{\mathrm{s}}}\).
	The path delays, Doppler shifts, and reference complex path gains
	are assumed to remain approximately constant over this block,
	while the path phases evolve according to their respective Doppler
	shifts.
	
	Let \((\mathbf S_\ell\mathbf s)[n]
	=\mathbf s[(n-\ell)\bmod N]\) denote the cyclic delay operator and
	\(\mathbf D_\nu=\operatorname{diag}
	(e^{-\mathrm{j}2\pi\nu n/N})_{n=0}^{N-1}\) denote the Doppler
	rotation matrix, where \(\nu\) is the Doppler shift normalized
	by the subcarrier spacing. Assuming a cyclic prefix (CP) of
	length \(L\) sufficient to accommodate the maximum integer path
	delay, the time-domain channel matrix associated with the
	\(k\)-th modulation symbol is expressed as
	\begin{align}
		\mathbf H_{\rm t}(k)
		&=\sum_{p=0}^{P-1}\tilde{\alpha}_{p,k}
		\mathbf D_{\nu_p}\mathbf S_{\ell_p},
		\label{eq:effective}
	\end{align}
	where \(P\) denotes the number of propagation paths, and
	\(\ell_p\) and \(\nu_p\) denote the delay and normalized Doppler
	shift of the \(p\)-th path, respectively. The time-varying
	complex path gain \(\tilde{\alpha}_{p,k}\) for \(0\le k<K_{\mathrm{s}}\) is given by
	\begin{align}
		\tilde{\alpha}_{p,k}
		=\alpha_p e^{-\mathrm{j}2\pi\nu_p
			[k(N+L)+L]/N},\label{eq:phase_law}
	\end{align}
	where \(\alpha_p\) is the reference complex path gain satisfying
	\(\sum_{p=0}^{P-1}|\alpha_p|^2=1\).
	
	After CP removal and waveform-specific demodulation, the
	effective channel matrix and the corresponding input-output
	relationship are given by
	\begin{align}
		\mathbf H_w(k)
		=\mathbf F_w^H\mathbf H_{\rm t}(k)\mathbf F_w,
	\end{align}
	and
		\begin{align}
		\mathbf y_k
		=\mathbf H_w(k)\mathbf x_k+\mathbf z_k.
	\end{align}
	Perfect CSI is assumed at the
	receiver. Owing to the unitarity of \(\mathbf F_w\), the
	demodulated noise remains circularly symmetric complex Gaussian,
	i.e., \(\mathbf z_k\sim\CNormal(\bm 0,N_0\mathbf I_N)\),
	with variance \(N_0/2\) per real dimension and independent samples across symbols.
	We use \(s=10\log_{10}(E_{\mathrm{s}}/N_0)\) in dB.
	
	\subsection{ML-Based Max-Log Detection}
	
	Both waveforms use the same ML vector search. The soft outputs use the max-log approximation to the bit posterior under uniform symbol priors.
	Specifically, assuming uniform symbol priors, the ML detector
	estimates the transmitted BPSK vector by solving
	\begin{equation}
		\hat{\mathbf x}_{\mathrm{ML}}
		=\arg\min_{\mathbf u\in\{\pm1\}^{N}}
		\norm{\mathbf y-\mathbf H_w\mathbf u}_2^{2}.
		\label{eq:ml_detection}
	\end{equation}
	To provide soft information for subsequent LDPC decoding,
	the LLR derived from the a posteriori probabilities (APPs) of
	the \(i\)-th bit is expressed as
	\begin{equation}
		L_i^{\mathrm{APP}}
		=
		\ln
		\frac{
			\displaystyle\sum_{\mathbf u\in\mathcal X_{i,+1}}
			\exp\left(-\frac{\norm{\mathbf y-\mathbf H_w\mathbf u}^{2}}{N_0}\right)
		}{
			\displaystyle\sum_{\mathbf u\in\mathcal X_{i,-1}}
			\exp\left(-\frac{\norm{\mathbf y-\mathbf H_w\mathbf u}^{2}}{N_0}\right)
		},
	\end{equation}
	where \(\mathcal X_{i,v}
	=\{\mathbf u\in\{\pm1\}^{N}:u_i=v\}\) denotes the set of
	candidate symbol vectors satisfying the bit constraint \(u_i=v\).
	
	Applying the max-log approximation yields
	\begin{equation}
		L_i^{\mathrm{APP}}\approx L_i\equiv
		\frac{d_{i,-1}(\mathbf y)-d_{i,+1}(\mathbf y)}{N_0},
		\label{eq:maxlog}
	\end{equation}
	where
	\begin{equation}
		d_{i,v}(\mathbf y)
		=
		\min_{\mathbf u\in\mathcal X_{i,v}}
		\norm{\mathbf y-\mathbf H_w\mathbf u}^{2}
	\end{equation}
	represents the minimum squared Euclidean distance under the
	corresponding bit constraint. A positive \(L_i\) favors
	\(b_i=0\), while its magnitude characterizes the reliability
	of the corresponding decision.
	
	Since the transmitted BPSK symbols are real-valued, we define
	the equivalent real-valued channel matrix as
	\begin{equation}
		\mathbf A_w=
		\begin{bmatrix}
			\Re\{\mathbf H_w\}\\
			\Im\{\mathbf H_w\}
		\end{bmatrix}.
	\end{equation}
	Accordingly, the real Gram matrix and the matched-filter
	output are given by
	\begin{align}
		\mathbf G_w
		=\mathbf A_w^{T}\mathbf A_w
		=\Re\{\mathbf H_w^H\mathbf H_w\},
	\end{align}
	and
		\begin{align}
		\mathbf r_w&=\Re\{\mathbf H_w^H\mathbf y\},
	\end{align}
	respectively. By expanding the squared Euclidean distance
	and omitting the candidate-independent term, the bit-constrained
	optimization can be equivalently expressed as
	\begin{equation}
		\min_{\mathbf u\in\mathcal X_{i,v}}
		\left(
		\mathbf u^{T}\mathbf G_w\mathbf u
		-2\mathbf r_w^{T}\mathbf u
		\right).
	\end{equation}
	The resulting optimization problems are solved using
	soft-output sphere decoding~\cite{studer2008sphere}.
	
	With exact bit-constrained searches, the hard decisions
	obtained from the max-log LLRs coincide with the joint ML
	solution almost surely. Consequently, this approach eliminates the potential performance degradation arising from suboptimal symbol searches, thereby facilitating a systematic investigation of the interplay between waveform modulation and channel decoding.
	
	\subsection{LDPC Coding and Belief-Propagation Decoding}
	
	To investigate the impact of coding rate on waveform-dependent
	performance, we consider an LDPC code ensemble with a fixed
	variable-node degree of three and adjustable check-node degrees.
	For a given design code rate \(R\), the check-node degrees are
	restricted to two consecutive integers \(d\) and \(d+1\),
	where \(d=\lfloor 3/(1-R)\rfloor\). Let \(q\) denote the
	fraction of edges connected to check nodes of degree \(d+1\).
	The design code rate is then given by
	\begin{equation}
		R=1-3\left(\frac{1-q}{d}+\frac{q}{d+1}\right).
		\label{eq:rate}
	\end{equation}
	This ensemble construction allows the code rate to be 
	flexibly adjusted by varying the check-node degree 
	distribution while keeping the variable-node degree fixed. 
	It thus provides a consistent framework for systematically 
	investigating the rate-dependent interaction between 
	waveform modulation and LDPC decoding, without introducing 
	additional variations in the variable-node degree distribution.
	
	At the receiver, the LLRs generated by the max-log detector
	are descrambled and deinterleaved to recover the channel
	LLRs \(C_i\) associated with the original codeword positions.
	These LLRs are subsequently passed to a BP decoder employing the flooding sum-product
	algorithm~\cite{kschischang2001factor}.
	Let \(v_{i\to a}^{(\ell)}\) and \(u_{a\to i}^{(\ell)}\)
	denote the variable-to-check and check-to-variable messages
	at the \(\ell\)-th decoding iteration, respectively.
	With initialization \(v_{i\to a}^{(0)}=C_i\), the message
	updates are given by
	\begin{align}
		u_{a\to i}^{(\ell)}
		&=2\operatorname{atanh}\left(
		\prod_{j\in\mathcal N(a)\setminus\{i\}}
		\tanh\left(\frac{v_{j\to a}^{(\ell-1)}}{2}\right)
		\right),\label{eq:check_update}\\
		v_{i\to a}^{(\ell)}
		&=C_i+
		\sum_{b\in\mathcal N(i)\setminus\{a\}}
		u_{b\to i}^{(\ell)},\label{eq:bp}
	\end{align}
	where \(\mathcal N(a)\) and \(\mathcal N(i)\) denote the
	sets of variable nodes connected to check node \(a\) and
	check nodes connected to variable node \(i\), respectively.
	The resulting APP LLR estimate is expressed as
	\begin{equation}
		L_{i,\mathrm{APP}}^{(\ell)}
		=C_i+\sum_{a\in\mathcal N(i)}u_{a\to i}^{(\ell)},
	\end{equation}
	from which the hard decision is obtained.
	
	\section{Statistical Characterization of Detector Soft Information}
	\label{sec:distribution}
	
	Since the detector-generated LLRs constitute the input
	to the LDPC decoder, their statistical characterization
	is essential for evaluating coded waveform performance.
	In this section, we derive an exact Gaussian-mixture
	representation of the signed max-log LLR distribution,
	characterize the impact of waveform modulation and
	channel propagation on this distribution, and
	investigate its implications for LDPC decoding.
	
	\subsection{Distribution of the Max-Log LLR}
	
	For a given \(w,k,\bm\alpha\), abbreviate \(\mathbf A_w(k),\mathbf G_w(k)\) as \(\mathbf A,\mathbf G\).
	The equivalent real-valued observation at the receiver is given by
	\begin{equation}
		\mathbf y_{\mathbb R}
		=\mathbf A\mathbf x+\mathbf z_{\mathbb R},
	\end{equation}
	where \(\mathbf z_{\mathbb R}\sim
	\Normal(\bm 0,N_0\mathbf I_{2N}/2)\).
	
	Let \(\mathbf a_i\) denote the \(i\)-th column of \(\mathbf A\),
	and let \(\bm\Pi_{-i}\) denote the orthogonal projector
	onto the subspace spanned by the remaining columns.
	Assuming that \(\mathbf G\) is positive definite, we define
	the normalized residual vector as
	\begin{equation}
		\mathbf v_i=
		\frac{(\mathbf I-\bm\Pi_{-i})\mathbf a_i}{\sqrt{\eta_i}},
		\label{eq:residual}
	\end{equation}
	where
	\(\eta_i=\norm{(\mathbf I-\bm\Pi_{-i})\mathbf a_i}_2^2
	=1/[\mathbf G^{-1}]_{ii}\)
	represents the residual energy of the \(i\)-th channel
	column after removing its projection onto the subspace
	spanned by the remaining columns.
	
	Define the scalar observation
	\(r_i^\perp=\mathbf v_i^T\mathbf y_{\mathbb R}\)
	and the complementary projection matrix
	\(\mathbf P_i=\mathbf I-\mathbf v_i\mathbf v_i^T\).
	By construction, \(\mathbf v_i\) is orthogonal to all
	channel columns except \(\mathbf a_i\).
	Consequently, the signal component along \(\mathbf v_i\)
	depends exclusively on the \(i\)-th transmitted symbol.
	For any candidate vector satisfying \(u_i=v\),
	the squared Euclidean distance can therefore be decomposed as
	\begin{equation}
		\norm{\mathbf y_{\mathbb R}-\mathbf A\mathbf u}_2^2
		=
		(r_i^\perp-v\sqrt{\eta_i})^2
		+\norm{\mathbf P_i(\mathbf y_{\mathbb R}
			-\mathbf A\mathbf u)}_2^2.
	\end{equation}
	Let
	\begin{equation}
		\widetilde d_{i,v}
		=
		\min_{\mathbf u\in\mathcal X_{i,v}}
		\norm{\mathbf P_i(\mathbf y_{\mathbb R}
			-\mathbf A\mathbf u)}_2^2
	\end{equation}
	denote the minimum projected distance under the
	corresponding bit constraint.
	Subtracting the two bit-constrained minimum distances yields
	\begin{align}
		d_{i,-1}-d_{i,+1}
		&=4\sqrt{\eta_i}\,r_i^\perp
		+\widetilde d_{i,-1}-\widetilde d_{i,+1},
		\label{eq:decompose}
	\end{align}
	where \(r_i^\perp=\sqrt{\eta_i}\,x_i+z_i^\perp\)
	and \(z_i^\perp=\mathbf v_i^T\mathbf z_{\mathbb R}
	\sim\Normal(0,N_0/2)\).
	Owing to the orthogonality of the two projection subspaces,
	\(z_i^\perp\) is statistically independent of
	\(\mathbf P_i\mathbf z_{\mathbb R}\).
	
	To characterize the reliability of the detector output
	relative to the transmitted bit, we introduce the signed
	LLR \(Z_i=x_iL_i\), whose positive and negative values
	correspond to correct and incorrect hard decisions,
	respectively.
	Combining \eqref{eq:maxlog} and \eqref{eq:decompose},
	the signed LLR can be expressed as
	\begin{align}
		Z_i
		&=\frac{4\eta_i}{N_0}
		+\frac{x_i(\widetilde d_{i,-1}
			-\widetilde d_{i,+1})}{N_0}
		\notag\\
		&\quad+
		\frac{4x_i\sqrt{\eta_i}
			\mathbf v_i^T\mathbf z_{\mathbb R}}{N_0}.
		\label{eq:signedLLR}
	\end{align}
	Since \(\widetilde d_{i,-1}\) and \(\widetilde d_{i,+1}\)
	depend only on the projected observation
	\(\mathbf P_i\mathbf y_{\mathbb R}\), the first two terms
	in \eqref{eq:signedLLR} become deterministic when
	conditioned on the effective channel, the transmitted
	vector \(\mathbf x\), and the projected observation.
	Hence, under these conditions, the signed LLR follows
	an exact Gaussian distribution given by
	\begin{align}
		Z_i\sim\Normal\left(M_i,\frac{8\eta_i}{N_0}\right),
		\label{eq:conditional}
	\end{align}
	where
	\(M_i=\frac{4\eta_i+
		x_i(\widetilde d_{i,-1}-\widetilde d_{i,+1})}{N_0}\).
	The first term of \(M_i\) represents the contribution
	of the orthogonal signal component, while the second
	captures the influence of competing symbol vectors
	under the two bit hypotheses.
	
	Let \(\mu_w\) denote the marginal distribution of
	the signed LLR at a uniformly sampled codeword position.
	By averaging over all modulation symbols and transmitted
	bit positions within the codeword, the corresponding
	cumulative distribution function (CDF) is obtained as
	\begin{equation}
		F_w(z)
		=
		\frac{1}{NK_{\mathrm s}}
		\sum_{k=0}^{K_{\mathrm s}-1}
		\sum_{i=0}^{N-1}
		\E\left[
		\Phi\left(
		\frac{z-M_i(k)}{\sqrt{8\eta_i(k)/N_0}}
		\right)
		\right],
		\label{eq:cdf}
	\end{equation}
	where \(\Phi(\cdot)\) denotes the standard Gaussian CDF.
	The expectation is taken over the randomly scrambled
	transmitted BPSK vectors and the projected noise,
	conditioned on the reference path gains and
	modulation-symbol index \(k\).
	
	It can be seen that \eqref{eq:cdf} establishes an exact Gaussian-mixture
	representation of the marginal signed LLR distribution,
	which jointly captures the effects of waveform modulation,
	channel propagation, and receiver noise.
	Although the detector outputs within each modulation
	symbol may remain statistically dependent, the marginal
	distribution serves as the input to the subsequent
	DE analysis under the long-interleaver
	assumptions established in Section~\ref{sec:prediction}.

	\subsection{Impact of Waveform and Channel on the LLR Distribution}
	\label{sec:path_geometry}
	
	Having established the exact representation of the
	max-log LLR distribution, we next investigate how
	waveform modulation and channel propagation shape
	this distribution through the received signal geometry.
	To this end, we characterize the real Gram matrix,
	which governs the Euclidean distances between BPSK
	candidate vectors in the max-log detector.
	
	Since both AFDM and OFDM employ unitary modulation
	matrices, their corresponding complex Gram matrices
	\(\mathbf H_w^H\mathbf H_w\) share the same eigenvalues
	for a given time-domain channel.
	However, the Euclidean distance between two finite-alphabet
	candidate vectors depends on their orientations relative
	to the corresponding modulation basis.
	Specifically, for two BPSK vectors \(\mathbf u_1\) and \(\mathbf u_2\), let \(\mathbf e=\mathbf u_1-\mathbf u_2\) denote their
	difference vector.
	The squared Euclidean distance between their noiseless
	observations is given by
	\begin{equation}
		\norm{\mathbf H_w\mathbf e}^2
		=\mathbf e^{T}\mathbf G_w\mathbf e.
	\end{equation}
	For candidate vectors differing in a single bit at
	position \(i\), the corresponding squared distance
	is \(4[\mathbf G_w]_{ii}\).
	For candidates differing in two bits at positions
	\(i\) and \(j\), the squared distance becomes $4[\mathbf G_w]_{ii}
	+4[\mathbf G_w]_{jj}
	+8\sigma_i\sigma_j[\mathbf G_w]_{ij}$,
	where \(\sigma_i,\sigma_j\in\{\pm1\}\) denote the
	signs of the corresponding symbol differences.

	These results reveal two fundamental characteristics
	of the received signal geometry. The diagonal entries
	of the real Gram matrix determine the separation
	between single-bit competitors, while its off-diagonal
	entries characterize the coupling between different
	symbol positions. Together, they determine the
	Euclidean distances among competing symbol vectors
	and hence influence the statistical properties of
	the max-log LLRs.

	\subsection{Implications of the LLR Distribution for LDPC Decoding}
	
	We next investigate how the resulting detector
	reliability distributions influence LDPC decoding.
	
	Let \(Z_I\) denote the signed LLR
	associated with a uniformly sampled transmitted bit, and let \(e_w\) denote its hard-decision error probability. Since \(\eta_i>0\), the mixture has no atom at zero and
	\begin{equation}
		e_w=F_w(0)
		=\frac{1}{NK_{\mathrm s}}
		\sum_{k=0}^{K_{\mathrm s}-1}
		\sum_{i=0}^{N-1}
		\Pr(Z_i(k)<0).
	\end{equation}
	To further characterize the reliability of erroneous
	decisions, we define the conditional tail probability
	\begin{equation}
		T_w(u)=\Pr(Z_I<-u\mid Z_I<0),
		\quad u>0.
	\end{equation}
	Furthermore, the corresponding unconditional tail probability can be expressed as
	\begin{equation} \label{eq:utp}
		D_w(u)=e_wT_w(u)=\Pr(Z_I<-u),
	\end{equation}
	which quantifies the probability of erroneous
	detector outputs whose LLR magnitudes exceed \(u\).
	
	Let \(\mu_w^-\) and \(\mu_w^+\) denote the conditional
	distributions of the signed LLR associated with
	incorrect and correct hard decisions, respectively.
	The complete signed LLR distribution can then be
	decomposed as
	\begin{equation}
		\mu_w=e_w\mu_w^-+(1-e_w)\mu_w^+.
		\label{eq:mixture}
	\end{equation}
	From the perspective of BP decoding, the three components
	in \eqref{eq:mixture} characterize different aspects of
	the detector output.
	The error probability \(e_w\) determines the initial
	fraction of incorrectly detected bits.
	The conditional distribution \(\mu_w^-\) characterizes
	the reliability of erroneous decisions and consequently
	the strength of extrinsic information required to
	correct them.
	Meanwhile, \(\mu_w^+\) determines the reliability of
	correctly detected bits, which can provide reliable
	extrinsic information to assist the decoding of
	other bits.
	
	Through the check-node and variable-node updates,
	these three components jointly govern the evolution
	of the decoding messages.
	In particular, highly reliable erroneous LLRs can
	propagate incorrect signs through check-node updates
	and counteract positive extrinsic information at
	variable nodes.
	Furthermore, since the magnitude of a check-node
	message is bounded by the smallest magnitude of
	its incoming messages, weakly reliable correct
	decisions may also limit the effectiveness of
	information propagation.
	
	Consequently, the coded performance depends on the
	complete signed LLR distribution rather than solely
	on the uncoded BER.
	To quantify the combined effects of these statistical
	components, the following section incorporates the
	derived LLR distribution into DE for
	coded performance prediction.
	
	\section{Distribution-Based Coded Performance Analysis}
	\label{sec:prediction}
	
	Building on the exact statistical characterization of
	the detector-generated LLRs, we employ DE
	to predict the coded BER and SNR thresholds of AFDM
	and OFDM. We further quantify the contributions of
	different LLR components to elucidate the interplay
	between waveform-dependent symbol detection and channel
	decoding.
	
	\subsection{Density Evolution and SNR Threshold Evaluation}
	
	The signed LLR distribution derived in
	Section~\ref{sec:distribution} characterizes the soft
	information entering the LDPC decoder.
	To evaluate the resulting coded performance, we adopt
	DE under the long-codeword and
	random-interleaving assumptions.
	
	Let $c_i$ denote the $i$-th coded bit and define
	$\sigma_i=1-2c_i$.
	After descrambling and deinterleaving, the signed LLRs
	are reindexed according to their codeword positions,
	such that $Z_i=\sigma_i C_i$.
	Similarly, the signed variable-to-check and
	check-to-variable messages are defined as
	\begin{equation}
		\bar v_{i\to a}^{(\ell)}
		=\sigma_i v_{i\to a}^{(\ell)},
		\quad
		\bar u_{a\to i}^{(\ell)}
		=\sigma_i u_{a\to i}^{(\ell)}.
	\end{equation}
	Since each check node satisfies the even-parity
	constraint, we have
	\begin{equation}
		\prod_{j\in\mathcal N(a)\setminus\{i\}}\sigma_j
		=\sigma_i.
	\end{equation}
	Together with the odd symmetry of the hyperbolic
	tangent and its inverse, this property ensures that
	the check-node update preserves its functional form
	under sign correction.
	The same holds for the variable-node update due to
	its additive structure.
	Consequently, the signed messages obey the same BP
	update rules as \eqref{eq:check_update} and \eqref{eq:bp},
	allowing DE to be initialized directly with the
	signed LLR distribution in \eqref{eq:cdf}.
	
	The applicability of DE relies on the asymptotic
	independence of the channel LLRs within a locally
	tree-like decoding graph.
	Although joint symbol detection may introduce
	statistical dependencies among LLRs within the same
	modulation block, the independently generated scrambling
	bits make the transmitted BPSK symbols independent and
	equiprobable, even for a fixed codeword.
	Together with independent noise realizations across
	modulation blocks, this ensures that the signed LLRs
	at fixed positions in distinct modulation blocks are
	mutually independent conditioned on the channel trajectory.
	
	Consider a fixed-depth computation tree containing
	$m$ distinct variable nodes.
	Under random interleaving, the probability that a
	given pair of variable nodes is mapped to the same
	modulation block is $(N-1)/(n_c-1)$.
	By the union bound, the probability of at least one
	such collision is bounded by
	$\binom{m}{2}(N-1)/(n_c-1)$.
	Furthermore, the total variation distance between
	sampling $m$ transmitted positions with and without
	replacement is upper bounded by $\binom{m}{2}/n_c$.
	Both bounds vanish as $n_c\rightarrow\infty$ for a
	fixed modulation dimension and decoding depth.
	Combined with the locally tree-like property of
	random LDPC ensembles~\cite{richardson2001capacity},
	these results justify treating the signed LLRs
	within the computation tree as asymptotically
	independent samples from the marginal distribution
	conditioned on the channel trajectory.
	
	Let $\mu_{w,s}$ denote the marginal signed LLR
	distribution at symbol SNR
	$s$, and let
	$F_{w,s}$ denote its CDF.
	The initial variable-to-check message distribution
	is given by $p^{(0)}=\mu_{w,s}$.
	Let $\boxplus$ denote the distributional operation
	associated with the check-node update on independent
	input messages, and let $*$ denote convolution.
	
	For the LDPC ensemble defined in \eqref{eq:rate},
	the edge fraction associated with check nodes of
	degree $d+1$ is given by
	\begin{equation}
		q=(d+1)\left[1-\frac{d(1-R)}{3}\right].
	\end{equation}
	Accordingly, the message distributions at the
	$\ell$-th iteration are recursively expressed as
	\begin{align}
		a^{(\ell)}
		&=(1-q)(p^{(\ell-1)})^{\boxplus(d-1)}
		+q(p^{(\ell-1)})^{\boxplus d},
		\label{eq:de_check}\\
		p^{(\ell)}
		&=\mu_{w,s}*(a^{(\ell)})^{*2},
		\label{eq:de_variable}\\
		p_{\mathrm{APP}}^{(\ell)}
		&=\mu_{w,s}*(a^{(\ell)})^{*3},
		\label{eq:de}
	\end{align}
	where $a^{(\ell)}$, $p^{(\ell)}$, and
	$p_{\mathrm{APP}}^{(\ell)}$ denote the distributions
	of the signed check-to-variable messages,
	variable-to-check messages, and APP LLRs, respectively.
	The convolution orders of two and three follow from
	the fixed variable-node degree of three, corresponding
	to extrinsic message generation and APP LLR computation,
	respectively.
	
	The coded BER after $T$ iterations is thus predicted as
	\begin{equation}
		P_{b,w}^{(T)}(R,s)
		=
		p_{\mathrm{APP}}^{(T)}((-\infty,0))
		+\frac{1}{2}p_{\mathrm{APP}}^{(T)}(\{0\}).
		\label{eq:coded_ber}
	\end{equation}
	For notational convenience, we denote the mapping
	from the input LLR distribution to the resulting
	coded BER by $\mathcal D_{R,T}(\cdot)$, such that \(P_{b,w}^{(T)}(R,s)=\mathcal D_{R,T}(\mu_{w,s})\).
	
	For numerical evaluation, we discretize the marginal
	LLR distribution over a uniform grid
	$\mathcal Z=\{z_j=j\Delta_z\}_{j=-J}^{J}$,
	where $\Delta_z$ denotes the grid resolution.
	The initial probability mass at each interior
	grid point is obtained directly from the CDF as
	\begin{equation}
		p^{(0)}[j]
		=
		F_{w,s}\left(z_j+\frac{\Delta_z}{2}\right)
		-
		F_{w,s}\left(z_j-\frac{\Delta_z}{2}\right).
		\label{eq:de_initial}
	\end{equation}
	The probability masses outside the retained grid
	are collected at its boundary points.
	To facilitate numerical evaluation, the Gaussian
	components in \eqref{eq:cdf} are accumulated using
	an auxiliary interpolation grid and FFT-based
	convolutions, as detailed in
	Appendix~\ref{app:numerics}.
	The underlying Gaussian-mixture representation
	remains unchanged, while the numerical accumulation
	introduces an additional interpolation error.
	
	The check-node update is evaluated using successive
	pairwise combinations of independent input messages.
	For two input LLRs $x$ and $y$, their combination
	is given by
	\begin{equation}
		\psi(x,y)
		=
		2\operatorname{atanh}
		\left[
		\tanh\left(\frac{x}{2}\right)
		\tanh\left(\frac{y}{2}\right)
		\right].
	\end{equation}
	The resulting probability mass is distributed between
	the two neighboring grid points through linear
	interpolation.
	The variable-node updates are evaluated through
	FFT-based discrete convolutions.
	The extrinsic messages are clipped to the LLR grid
	before the subsequent check-node update, while the
	full support of the APP distribution is retained
	for BER computation.
	
	After $T$ iterations, the coded BER is numerically
	evaluated as
	\begin{equation}
		P_{b,w}^{(T)}(R,s)
		\approx
		\sum_{j<0}p_{\mathrm{APP}}^{(T)}[j]
		+\frac{1}{2}p_{\mathrm{APP}}^{(T)}[0].
		\label{eq:discrete_ber}
	\end{equation}
	The detailed numerical implementation is provided
	in Appendix~\ref{app:numerics}.
	Unlike Gaussian-approximation-based DE, this procedure
	retains the full shape of the discretized LLR
	distributions throughout the decoding iterations.
	
	Based on the predicted coded BER, we define the SNR
	threshold as the minimum SNR required to achieve
	a target BER $\epsilon$ after $T$ decoding iterations,
	i.e.,
	\begin{equation}
		\gamma_w(R;T,\epsilon)
		=
		\inf\left\{
		s:P_{b,w}^{(T)}(R,s)\leq\epsilon
		\right\}.
		\label{eq:threshold}
	\end{equation}
	
	To determine the threshold numerically, the coded
	BER is first evaluated over an SNR grid.
	Let $s_{\mathrm l}$ and $s_{\mathrm u}$ denote
	the first pair of adjacent SNR points satisfying
	\begin{equation}
		P_{b,w}^{(T)}(R,s_{\mathrm l})>\epsilon
		\geq P_{b,w}^{(T)}(R,s_{\mathrm u}).
	\end{equation}
	Within this interval, the input LLR distribution
	is approximated by
	\begin{equation}
		\mu_{w,s}
		\approx
		(1-\lambda)\mu_{w,s_{\mathrm l}}
		+\lambda\mu_{w,s_{\mathrm u}},
		\label{eq:distribution_interpolation}
	\end{equation}
	where $\lambda=(s-s_{\mathrm l})/
	(s_{\mathrm u}-s_{\mathrm l})$.
	Assuming a single downward crossing within the
	bracket, the SNR threshold is refined by repeatedly
	evaluating DE with the interpolated input distribution
	through a bisection search.
	
	The relative coded performance of AFDM and OFDM
	is then characterized by the SNR gap
	\begin{equation}
		\Delta\gamma(R;T,\epsilon)
		=
		\gamma_{\OFD}(R;T,\epsilon)
		-\gamma_{\A}(R;T,\epsilon).
		\label{eq:gap}
	\end{equation}
	Positive and negative values of $\Delta\gamma$
	indicate performance advantages of AFDM and OFDM,
	respectively.
	Evaluating this metric across different code rates
	under identical channel conditions reveals the
	rate-dependent performance of the two waveforms.
	
	The above framework establishes a direct mapping
	from the detector-generated LLR distribution to
	the coded BER and SNR threshold.
	At finite codeword lengths, the DE prediction
	remains approximate due to residual dependencies
	among detector-generated LLRs and cycles within
	the LDPC graph.
	
	\subsection{LLR-Distribution-Based Threshold Attribution}
	\label{sec:threshold_attribution}
	
	While the preceding analysis predicts the coded
	performance from the complete LLR distribution,
	we further investigate how its individual statistical
	components contribute to the SNR gap between
	AFDM and OFDM.
	Recall the decomposition in \eqref{eq:mixture},
	\begin{equation}
		\mu_w=e_w\mu_w^-+(1-e_w)\mu_w^+,
	\end{equation}
	where $e_w$ characterizes the initial detection error
	probability, and $\mu_w^-$ and $\mu_w^+$ describe
	the reliabilities of incorrect and correct decisions,
	respectively.
	
	For a continuous signed LLR distribution, these
	components can be directly extracted from the
	marginal CDF as $e_w=F_w(0)$ and
	\begin{align}
		F_w^-(z)
		&=\frac{F_w(\min\{z,0\})}{e_w},\\
		F_w^+(z)
		&=\frac{[F_w(z)-e_w]_+}{1-e_w},
		\label{eq:conditional_cdfs}
	\end{align}
	provided that $0<e_w<1$, where $[x]_+=\max\{x,0\}$. 
	The corresponding decomposition of the discretized
	LLR distribution is detailed in
	Appendix~\ref{app:numerics}.
	
	For a given code rate and channel configuration,
	define the component index set
	$\mathcal I=\{e,-,+\}$.
	For any subset $S\subseteq\mathcal I$, we construct
	a hybrid LLR distribution
	\begin{equation}
		\mu_S(s)
		=
		e_S(s)\mu_S^-(s)
		+[1-e_S(s)]\mu_S^+(s),
	\end{equation}
	where the components indexed by $S$ are obtained
	from AFDM and the remaining components are obtained
	from OFDM, all evaluated at the same symbol SNR $s$.
	
	The corresponding coded BER is obtained through DE,
	and the associated SNR threshold is defined as
	\begin{equation}
		\Gamma(S)
		=
		\inf\left\{
		s:\mathcal D_{R,T}(\mu_S(s))\leq\epsilon
		\right\}.
		\label{eq:hybrid_threshold}
	\end{equation}
	By construction,
	$\Gamma(\varnothing)=\gamma_{\OFD}$ and
	$\Gamma(\mathcal I)=\gamma_{\A}$.
	
	Due to the nonlinear nature of BP decoding, the
	threshold contribution of an individual LLR component
	generally depends on the remaining components.
	To account for such interactions, we average the
	marginal threshold reduction over all six possible
	orders of component replacement.
	Let $S_{\pi,j}$ denote the subset of components
	preceding component $j$ in replacement order $\pi$.
	The average threshold contribution associated
	with component $j$ is defined as
	\begin{equation}
		C_j
		=
		\frac{1}{6}\sum_\pi
		\left[
		\Gamma(S_{\pi,j})
		-\Gamma(S_{\pi,j}\cup\{j\})
		\right].
		\label{eq:shapley}
	\end{equation}
	Since each replacement sequence starts from OFDM
	and terminates at AFDM, these contributions satisfy
	\begin{equation}
		\Delta\gamma=C_e+C_-+C_+.
		\label{eq:gap_decomposition}
	\end{equation}
	Consequently, only $2^3=8$ distinct thresholds
	are required to evaluate the three contributions.
	
	A positive contribution indicates that replacing
	the corresponding OFDM LLR component with its
	AFDM counterpart reduces the required SNR on average.
	Evaluating these contributions across different
	code rates reveals how the initial detection error
	probability and the reliabilities of correct and
	incorrect decisions jointly influence the relative
	coded performance.
	
	
	\begin{figure*}[!t]
	\centering
	\includegraphics[width=\textwidth]{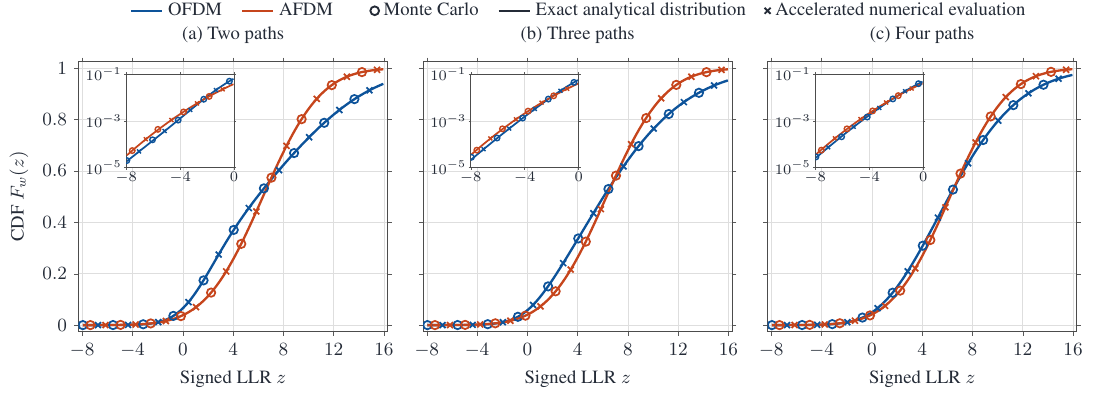}
	\caption{Signed max-log LLR CDFs at $E_{\mathrm{s}}/N_0=2.3$~dB.
		The insets show the negative tail on a logarithmic scale.
		Circles denote independent detector simulations, solid lines
		show direct evaluation of \eqref{eq:cdf}, and crosses show
		the accelerated evaluation of Appendix~\ref{app:numerics}.}
	\label{fig:law}
\end{figure*}	
	\section{Numerical Results}
	\label{sec:results}

	In this section, we validate the derived max-log LLR
	distribution and the proposed distribution-based
	coded performance analysis through numerical
	experiments.
	Unless otherwise specified, the modulation dimension
	and CP length are set to $N=32$ and $L=3$,
	respectively.
	The AFDM parameters are configured as
	$c_{1,\A}=3/(2N)$ and $c_{2,\A}=\sqrt{2}/N^2$.
	Each LDPC codeword spans $K_{\mathrm s}=672$
	modulation symbols, corresponding to a codeword
	length of $n_c=21\,504$ bits.
	The maximum number of BP iterations is set to
	$T=100$.
	
	Three multipath channels are considered to investigate
	the waveform-dependent performance under different
	channel conditions.
	For a channel with $P$ propagation paths, the path
	delays are set to $\ell_p=p$, and the relative path
	powers $P_p$ are given by the first $P$ entries of
	$(0,-6,-10,-13)$~dB.
	The normalized reference path gains are given by \(\alpha_p=
	10^{P_p/20}/
	{\sqrt{\sum_{r=0}^{P-1}10^{P_r/10}}}\).
	The normalized Doppler vectors associated with the
	three channels are specified as \(\bm\nu_2=(0,0)\), \(\bm\nu_3=(0,-0.43,0.25)\), and \(\bm\nu_4=(0,-0.70,0.49,-0.28)\).
	

	\subsection{Validation of the Max-Log LLR Distribution}
	
Fig.~\ref{fig:law} compares the signed max-log LLR distributions
of AFDM and OFDM over the three considered channels
at $E_{\mathrm s}/N_0=2.3$~dB.
The results are obtained using independent detector
MC simulations, direct numerical
evaluation of the exact distribution in
\eqref{eq:cdf}, and the accelerated numerical
evaluation described in Appendix~\ref{app:numerics}.
For each waveform and channel, $65\,536$ independent
sampling trials are used for detector MC simulations,
and another $65\,536$ trials are used for evaluating
the Gaussian-mixture distribution.
The discretization parameters are set to $h=0.1$,
$J=160$, and $\Delta_\sigma=0.12$.

As observed, the theoretically derived distributions
exhibit excellent agreement with the independent
MC results for both waveforms across all three
channel configurations.
Moreover, the accelerated numerical evaluation
closely reproduces the direct evaluation of the
Gaussian-mixture distribution, demonstrating the
accuracy of the accelerated implementation.

Beyond validating the derived distribution,
Fig.~\ref{fig:law} reveals an important distinction
between the detection error probability and the
reliability of erroneous decisions.
Although AFDM achieves a lower detection error
probability at the considered SNR, its signed LLR
distribution exhibits a heavier negative tail than
that of OFDM at sufficiently negative LLR values.
Taking the four-path channel as an example,
the detection error probabilities $e_w$ of AFDM and
OFDM are $0.04150$ and $0.04963$, respectively.
However, the unconditional tail probabilities
$D_w(6)$ are $3.15\times10^{-4}$ and
$2.27\times10^{-4}$, respectively.
The corresponding conditional tail probabilities
$T_w(6)$ are approximately $0.76\%$ and $0.46\%$.
These results indicate that, despite its lower
detection error probability, AFDM generates a
larger proportion of highly confident erroneous LLRs,
which may be more difficult to correct during
BP decoding.

Therefore, the detection error probability alone
is insufficient to characterize the quality of
soft information available to the channel decoder,
motivating the subsequent evaluation of coded
performance based on the complete LLR distribution.

	\subsection{Coded BER Performance Prediction}
	\begin{figure*}[!t]
		\centering
		\includegraphics[width=\textwidth]{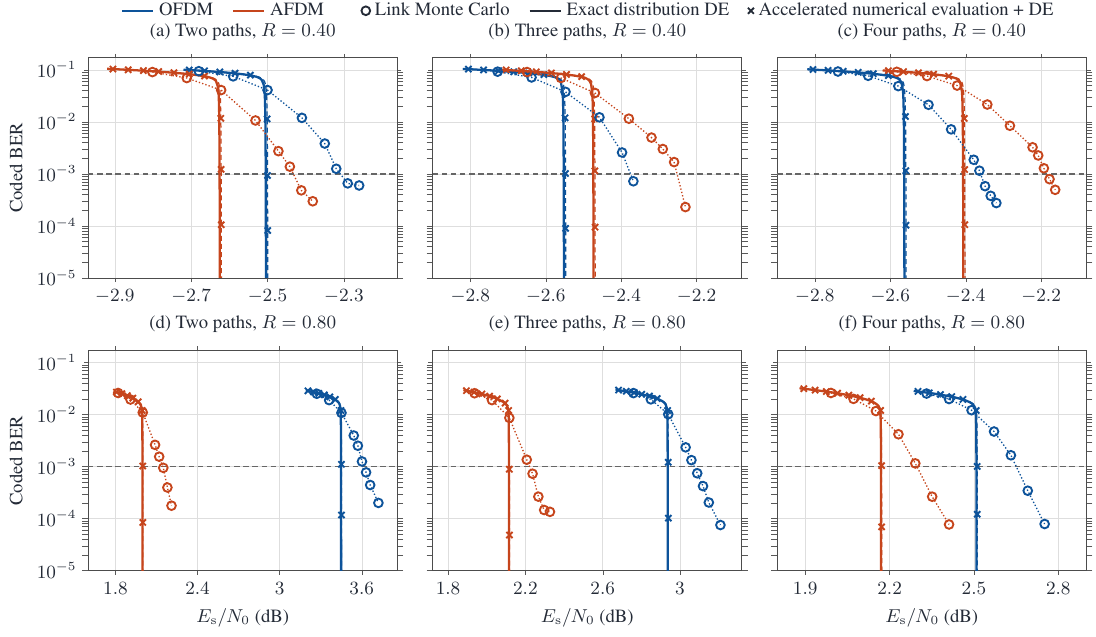}
		\caption{Coded BER for the same three channels at
			$R=0.40$ (top) and $R=0.80$ (bottom).
			Solid lines use direct Gaussian bin probabilities in DE.
			Dashed curves with crosses use the accelerated mixture
			in the same recursion. Circles show the finite-length
			LDPC link, with dotted lines connecting positive estimates.
			Horizontal dashed lines mark the target BER of $10^{-3}$.}
		\label{fig:ber}
	\end{figure*}
	Fig.~\ref{fig:ber} presents the coded BER performance of AFDM
	and OFDM at code rates $R=0.40$ and $R=0.80$ over
	the three considered channels.
	Both the direct and accelerated evaluations of
	the signed LLR distributions are incorporated into
	the DE framework developed in Section~\ref{sec:prediction}.
	At each SNR grid point, the input distribution is
	evaluated using $24\,576$ sampling trials.
	
	For comparison, end-to-end MC simulations are
	performed with actual LDPC encoding, waveform
	transmission, max-log detection, and BP decoding.
	The two waveforms share the same LDPC graphs,
	information bits, interleavers, scrambling masks,
	and standardized noise realizations.
	To approximate the ensemble-averaged performance 
	and mitigate the influence of individual LDPC graph 
	structures, the MC results are averaged over multiple 
	randomly generated parity-check matrices satisfying 
	the prescribed degree distribution.
	Four graph realizations are used for the two- and
	three-path channels, and twelve are used for the
	four-path channel.
	
	It can be observed that the coded BER curves
	obtained using the direct and accelerated LLR
	distribution evaluations are almost indistinguishable, demonstrating that the accelerated evaluation
	maintains sufficient distributional accuracy for
	coded performance prediction.
	Compared with DE, the finite-length MC simulations
	exhibit less abrupt waterfall transitions and
	require slightly higher SNRs to achieve the
	target BER.
	These discrepancies reflect the limitations of
	asymptotic DE in predicting finite-length coding
	performance, together with differences in message
	discretization and clipping.
	
	Nevertheless, the proposed analysis accurately
	captures the relative performance of AFDM and OFDM.
	At $R=0.40$, AFDM outperforms OFDM on the two-path
	channel, whereas OFDM achieves superior performance
	on the three- and four-path channels.
	At $R=0.80$, AFDM consistently outperforms OFDM
	across all three channel configurations.
	The agreement in waveform ordering demonstrates
	that the proposed distribution-based analysis
	effectively captures the interaction between
	symbol detection and channel decoding.
	More importantly, the results reveal that the
	relative performance of the two waveforms is
	strongly dependent on the coding rate, motivating
	a more systematic comparison in the following
	subsection.

	\subsection{Rate-Dependent Performance Comparison}
	\begin{figure}[!t]
		\centering
		\includegraphics[width=0.9\columnwidth]{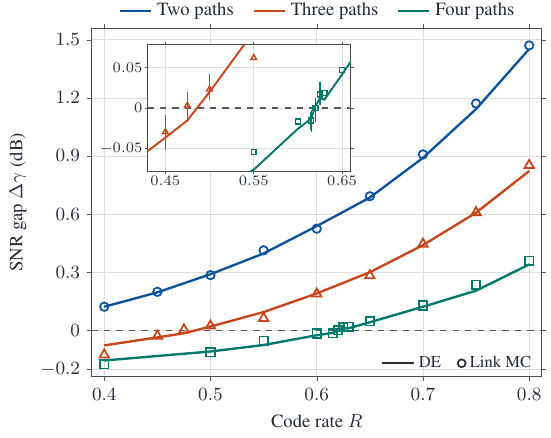}
		\caption{SNR gap at coded BER $10^{-3}$. Lines connect
			accelerated DE predictions. Circles, triangles, and
			squares show link MC for two, three, and four paths.
			The inset shows pointwise $95\%$ bootstrap intervals
			at six rates near the crossings.
			Positive gaps favor AFDM.}
		\label{fig:rate}
	\end{figure}
	To systematically characterize the impact of coding
	rate on waveform-dependent performance, Fig.~\ref{fig:rate}
	presents the SNR gap defined in \eqref{eq:gap}
	over the rate range $0.40\leq R\leq0.80$,
	with a target coded BER of $\epsilon=10^{-3}$.
	The theoretical results are obtained using DE
	with accelerated LLR distribution evaluation,
	while the reference results are obtained from
	end-to-end MC simulations.
	
	As observed, the SNR gap increases with the coding
	rate across all three channel configurations,
	indicating that AFDM becomes increasingly favorable
	as the coding rate increases.
	Nevertheless, the performance evolution exhibits
	distinct channel-dependent characteristics.
	
	For the two-path channel, AFDM consistently achieves
	superior coded performance throughout the considered
	rate range.
	In contrast, for the three- and four-path channels,
	OFDM outperforms AFDM at low coding rates,
	whereas the performance ordering is reversed
	at higher rates.
	The corresponding performance crossings predicted
	by DE occur at approximately $R=0.486$ and
	$R=0.619$, respectively, in close agreement
	with the MC estimates of $R=0.473$ and $R=0.620$.
	
	
	Despite the absolute threshold offsets observed
	in Fig.~2, the proposed analysis accurately
	predicts the SNR gap between the two waveforms.
	To understand this behavior, let
	$\delta_w=\gamma_w^{\mathrm{MC}}
	-\gamma_w^{\mathrm{DE}}$ denote the absolute
	threshold offset.
	The SNR gap prediction error can then be expressed
	as \(\Delta\gamma^{\mathrm{MC}}
	-\Delta\gamma^{\mathrm{DE}}
	=\delta_{\OFD}-\delta_{\A}\).
	For the four-path channel, the mean absolute
	threshold offsets are $0.173$ and $0.167$~dB
	for OFDM and AFDM, respectively.
	Their substantial cancellation results in a
	mean absolute SNR gap error of only $0.0113$~dB.
	The corresponding errors for the two- and
	three-path channels are $0.0120$ and $0.0166$~dB,
	respectively.
	
	These results confirm the effectiveness of the
	proposed framework in predicting the relative
	coded performance of different waveforms.
	Furthermore, they reveal that the performance
	advantage of a waveform is not solely determined
	by its modulation structure or uncoded detection
	performance, but also by how the detector-generated
	soft information interacts with the channel code.

	\subsection{Attribution of the SNR Gap}
	\begin{figure}[!t]
		\centering
		\includegraphics[width=0.9\columnwidth]{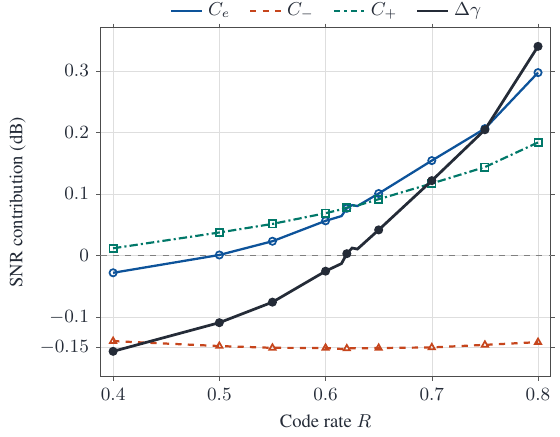}
		\caption{Four-path threshold attribution at BER $10^{-3}$.
			The three signed contributions in \eqref{eq:shapley}
			sum to the DE gap in Fig.~\ref{fig:rate} at every sampled
			rate. The horizontal dashed line denotes zero.}
		\label{fig:attribution}
	\end{figure}
	To further elucidate the underlying mechanism
	of the rate-dependent performance difference,
	Fig.~\ref{fig:attribution} decomposes the SNR gap of the four-path
	channel into three contributions based on (\ref{eq:gap_decomposition}), namely,
	$C_e$, $C_-$, and $C_+$, associated with the
	detection error probability and the conditional
	reliability distributions of incorrect and
	correct decisions, respectively.
	
	A notable observation is that $C_-$ remains
	negative throughout the considered rate range,
	indicating that the reliability distribution of
	incorrect AFDM decisions is consistently less
	favorable to BP decoding.
	This observation is consistent with the negative-tail
	characteristics identified in Fig.~\ref{fig:law}, where AFDM
	exhibits a relatively high probability of
	high-confidence erroneous decisions.
	
At low coding rates, this unfavorable reliability
component dominates the overall performance difference.
In particular, the negative contribution $C_-$
substantially outweighs the small positive contribution
$C_+$, while the error-probability component $C_e$
is also unfavorable.
Consequently, OFDM achieves superior coded performance.

As the coding rate increases, the contributions
of the detection error probability and the reliability
of correct decisions become increasingly favorable
to AFDM, while the negative contribution of erroneous
decisions remains relatively stable.
The increasing positive contributions gradually
compensate for the negative contribution $C_-$,
leading to a vanishing SNR gap near the performance
reversal boundary.

At higher coding rates, the positive contributions
$C_e$ and $C_+$ outweigh the negative contribution
$C_-$, resulting in an increasing performance
advantage of AFDM over OFDM.
	
	Interestingly, the negative contribution $C_-$
	exhibits a relatively weak rate dependence
	compared with the other two components.
	The observed performance reversal therefore
	arises primarily from the increasing favorable
	contributions of the detection error probability
	and correct-decision reliability, rather than
	from the disappearance of the erroneous-decision
	penalty.
	
	It should be emphasized that varying the coding
	rate changes both the check-node degree distribution
	and the operating SNR required to achieve the
	target BER.
	The resulting contributions therefore characterize
	the interplay between detector statistics and
	channel decoding at their respective operating
	points.
	These findings demonstrate that the complete
	LLR distribution, rather than the uncoded BER
	alone, is essential for understanding and
	predicting coded waveform performance.
	\begin{figure*}[!t]
		\centering
		\includegraphics[width=0.9\textwidth]{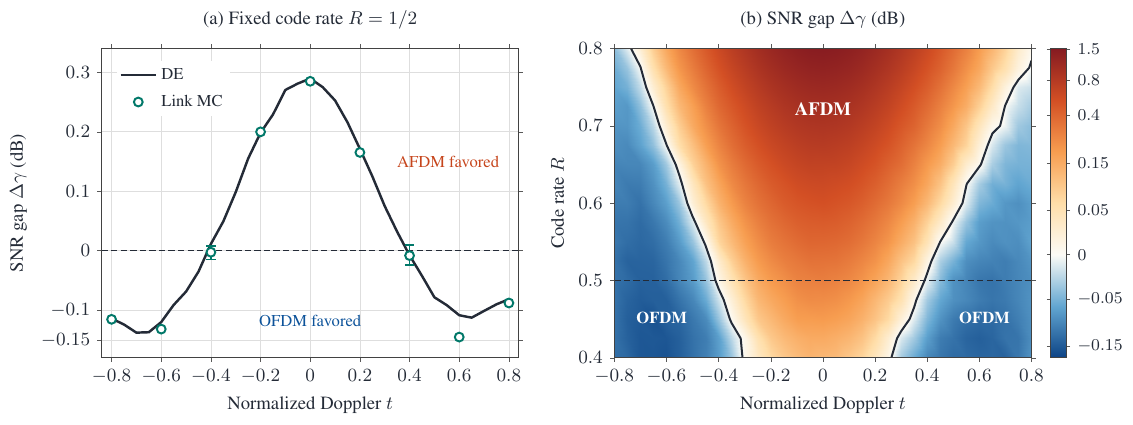}
		\caption{Joint impact of Doppler and coding rate on the
			SNR gap at a target coded BER of $10^{-3}$.
			(a) DE predictions and end-to-end MC results at $R=1/2$,
			with pointwise $95\%$ bootstrap confidence intervals
			at $t=\pm0.4$.
			(b) DE-predicted SNR gap as a function of Doppler
			and coding rate. The solid curves indicate the
			zero-gap boundaries, while the dashed line
			corresponds to the fixed-rate slice in (a).
			Warm and cool colors indicate performance advantages
			of AFDM and OFDM, respectively.
			A nonlinear color scale is used to highlight
			small performance gaps near zero.}
		\label{fig:doppler_rate}
	\end{figure*}
\subsection{Joint Impact of Doppler and Coding Rate}
\label{sec:doppler_rate}

To further investigate the impact of channel conditions
on the relative performance of AFDM and OFDM, we consider
the two-path channel in Fig.~\ref{fig:rate} and vary the
normalized Doppler of the delayed path, i.e.,
$\bm\nu_2(t)=(0,t)$, while keeping the remaining channel
parameters unchanged.
Our objective is to identify the performance boundary
separating the operating regions in which each waveform
is preferred.

Fig.~\ref{fig:doppler_rate}(a) shows the SNR gap as a
function of normalized Doppler at a fixed coding rate
of $R=1/2$.
Although AFDM exhibits a clear performance advantage
in the static channel, this advantage diminishes as
the Doppler magnitude increases, with performance
reversals occurring near $t=\pm0.4$.
The close agreement between the DE predictions and
end-to-end MC results demonstrates the capability of
the proposed framework to identify the transition
between the AFDM- and OFDM-favored regions.

Fig.~\ref{fig:doppler_rate}(b) further characterizes
the relative performance of the two waveforms in
the joint Doppler--coding-rate plane.
In particular, the zero-gap contours establish a
waveform selection boundary, separating the operating
regions in which AFDM and OFDM require lower SNRs,
respectively, to achieve the same target coded BER.
As the coding rate increases, the AFDM-favored region
gradually expands, indicating that the relative
performance advantage of a waveform cannot be
determined by the Doppler condition alone.

More importantly, the proposed framework enables
the identification of such performance boundaries
without exhaustive end-to-end coded simulations,
providing a theoretical basis for waveform selection
under different channel and coding configurations.
Although the specific boundaries obtained here are
channel-dependent, the proposed methodology offers
a unified approach to identifying the favorable
operating regions of AFDM and OFDM under more
diverse propagation conditions.

	\section{Conclusion}
	\label{sec:conclusion}
This paper developed a unified distribution-based framework
for evaluating the relative performance of LDPC-coded
AFDM and OFDM.
An exact conditional Gaussian representation of the
signed max-log LLRs was derived, establishing a mathematical
connection between waveform modulation, channel propagation,
and detector-output statistics.
By incorporating the resulting LLR distributions into
density evolution, the proposed framework enables the
prediction of coded BER and SNR thresholds under
long-codeword and random-interleaving assumptions.
Numerical results demonstrated close agreement between
the predicted relative performance and end-to-end
Monte Carlo simulations.

The threshold attribution analysis revealed that
highly confident erroneous decisions can offset
the benefits of a lower detection error probability.
For the considered channel configurations, AFDM becomes
increasingly favorable at higher coding rates, whereas
OFDM can achieve superior performance at lower coding
rates under certain propagation conditions.
Furthermore, the proposed framework enables the
identification of performance boundaries separating
the favorable operating regions of the two waveforms,
providing a theoretical basis for waveform selection.
These findings demonstrate that the performance advantage
of AFDM should be assessed jointly with channel conditions,
symbol detection, and channel coding, rather than solely
from uncoded performance.

	
	\appendices
	\section{Numerical Evaluation of the LLR Distributions and Density Evolution}
	\label{app:numerics}
	
	\subsection{Sampling and Discretization of the LLR Distribution}
	
	To numerically evaluate the Gaussian-mixture
	representation in \eqref{eq:cdf}, we discretize the
	signed LLR distribution over the uniform grid
	$z_j=jh$, $-J\leq j\leq J$, where $h=\Delta_z$.
	The lower and upper boundaries of the $j$-th bin
	are defined as $l_j=z_j-h/2$ and $u_j=z_j+h/2$,
	except that $l_{-J}=-\infty$ and $u_J=+\infty$.
	According to \eqref{eq:conditional}, the probability
	mass contributed by a Gaussian component with mean
	$m$ and standard deviation $\sigma$ is given by
	\begin{equation}
		p_j(m,\sigma)
		=\Phi\left(\frac{u_j-m}{\sigma}\right)
		-\Phi\left(\frac{l_j-m}{\sigma}\right).
		\label{eq:app_bin_mass}
	\end{equation}
	The resulting bins partition the real line, ensuring
	that $\sum_{j=-J}^{J}p_j(m,\sigma)=1$.
	
	The expectation in \eqref{eq:cdf} is evaluated
	through $B$ independent sampling trials.
	In the $b$-th trial, a modulation-symbol index $k_b$
	is uniformly sampled from the codeword, together
	with an equiprobable BPSK vector and an independent
	noise realization.
	Let $m_{bi}$ denote the realization of $M_i(k_b)$
	in \eqref{eq:conditional}, and define
	$\sigma_{bi}=\sqrt{8\eta_i(k_b)/N_0}$.
	The initial probability mass in \eqref{eq:de_initial}
	is then estimated as
	\begin{align}
		\widehat p^{(0)}[j]
		&=\frac{1}{B}\sum_{b=1}^{B}U_{bj},\\
		U_{bj}
		&=\frac{1}{N}\sum_{i=0}^{N-1}
		p_j(m_{bi},\sigma_{bi}).
	\end{align}
	This procedure analytically integrates out the
	orthogonal noise component in \eqref{eq:conditional},
	while averaging over the transmitted BPSK vectors,
	projected noise, and modulation-symbol indices.
	Conditioned on the channel trajectory, the resulting
	estimator satisfies
	\begin{equation}
		\E[\widehat p^{(0)}[j]]=p^{(0)}[j],
		\quad
		\operatorname{Var}(\widehat p^{(0)}[j])
		=\frac{\operatorname{Var}(U_{1j})}{B},
	\end{equation}
	where $\operatorname{Var}(U_{1j})$ accounts for the
	statistical dependencies among the $N$ symbol
	positions within each sampling trial.
	
	To facilitate the evaluation of large Gaussian
	mixtures, we further introduce an auxiliary grid
	for the component means and standard deviations,
	given by $ah$ and $r\Delta_\sigma$, respectively,
	where $a\in\mathbb Z$ and $r\geq 1$ is an integer.
	Define the linear interpolation kernel
	$t(x)=[1-|x|]_+$ and
	$v_{bi}=\max\{1,\sigma_{bi}/\Delta_\sigma\}$.
	The accumulated mixture weight at each auxiliary
	grid point is given by
	\begin{equation}
		H_r[a]
		=
		\frac{1}{BN}\sum_{b,i}
		t(m_{bi}/h-a)t(v_{bi}-r).
	\end{equation}
	Each Gaussian component therefore contributes to
	at most four neighboring auxiliary grid points.
	The lower bound on $v_{bi}$ ensures a positive
	standard deviation for every Gaussian component.
	
	For a given standard deviation $r\Delta_\sigma$,
	define the discretized centered Gaussian kernel
	as
	\begin{equation}
		K_r[n]
		=
		\Phi\left(\frac{(n+1/2)h}{r\Delta_\sigma}\right)
		-
		\Phi\left(\frac{(n-1/2)h}{r\Delta_\sigma}\right).
	\end{equation}
	Since a mean shift of $ah$ corresponds to a shift
	of $a$ grid points, the discretized Gaussian mixture
	can be approximated as
	\begin{equation}
		\widetilde p[n]
		=
		\sum_r(H_r*K_r)[n].
	\end{equation}
	The resulting convolutions are evaluated efficiently
	using FFTs on an extended grid.
	The probability masses beyond the retained LLR range
	are subsequently collected at the boundary points
	$\pm J$, and the resulting mass vector is normalized.
	
	Increasing the number of sampling trials $B$
	reduces the variance of the mixture estimator,
	whereas the interpolation error depends on the
	resolutions $h$ and $\Delta_\sigma$.
	For the direct reference curves in Figs.~\ref{fig:law}
	and~\ref{fig:ber}, we evaluate \eqref{eq:app_bin_mass}
	without interpolating the Gaussian parameters.
	
	\subsection{Numerical Implementation of DE}
	
	For two discretized input distributions $p_1$ and
	$p_2$, we evaluate the check-node update by
	distributing the probability associated with each
	pair of input LLRs between the two neighboring
	output grid points.
	Specifically, the discretized check-node operation
	is given by
	\begin{equation}
		\begin{aligned}
			(p_1\boxplus_h p_2)[k]
			&=\sum_{i,j}p_1[i]p_2[j]\,
			\omega_k(\psi(z_i,z_j)),\\
			\omega_k(y)
			&=\left[1-\frac{|y-z_k|}{h}\right]_+,
		\end{aligned}
		\label{eq:discrete_check}
	\end{equation}
	where $\psi(\cdot,\cdot)$ denotes the pairwise
	check-node combination defined in
	Section~\ref{sec:prediction}.
	
	Since $|\psi(z_i,z_j)|\leq\min\{|z_i|,|z_j|\}$,
	the combined LLR lies within the retained grid.
	For an output $y=z_k+\alpha h$, where
	$0\leq\alpha\leq1$, the interpolation assigns
	weights $1-\alpha$ and $\alpha$ to $z_k$ and
	$z_{k+1}$, respectively.
	This operation preserves both the probability
	mass and the first moment of the combined LLR.
	For a check node with $b>2$ input messages,
	the operation is recursively evaluated by
	partitioning the inputs into two groups of sizes
	$\lfloor b/2\rfloor$ and $\lceil b/2\rceil$.
	
	The variable-node convolutions in
	\eqref{eq:de_variable} and \eqref{eq:de} are
	evaluated using FFTs.
	Let $P_0$ and $A_\ell$ denote the discrete Fourier
	transforms of the zero-padded mass vectors
	$p^{(0)}$ and $a^{(\ell)}$, respectively.
	The inverse transforms of $P_0A_\ell^2$ and
	$P_0A_\ell^3$, with elementwise products, yield
	the extrinsic and APP LLR distributions,
	whose supports extend over the index ranges
	$[-3J,3J]$ and $[-4J,4J]$, respectively.
	In our implementation, $J=160$ and a 2048-point FFT
	is employed to accommodate the maximum convolution
	length of $8J+1=1281$ without circular aliasing.
	
	Before the subsequent check-node update, the
	extrinsic distribution is clipped to the retained
	LLR grid.
	Let $v_\ell[n]$ denote the probability mass at
	$nh$ before clipping, and define
	$c_J(n)=\min\{J,\max\{-J,n\}\}$.
	The clipped variable-to-check distribution is
	obtained as
	\begin{equation}
		p^{(\ell)}[j]
		=
		\sum_{n:\,c_J(n)=j}v_\ell[n].
	\end{equation}
	In contrast, the APP LLR distribution retains its
	full support for BER evaluation according to
	\eqref{eq:discrete_ber}.
	
	For SNR threshold evaluation in the considered
	physical channels, the initial SNR bracket is
	refined to a width of at most $0.125$~dB.
	Keeping the two endpoint distributions fixed,
	we perform ten bisection steps with respect to
	the interpolation parameter $\lambda$ in
	\eqref{eq:distribution_interpolation}.
	At each step, the coded BER is evaluated by DE
	using the interpolated input distribution.
	The midpoint of the final SNR interval is
	reported as the threshold estimate.
	The resulting interval width is at most
	$0.125/2^{10}\approx1.22\times10^{-4}$~dB.
	This value characterizes only the numerical
	search resolution, rather than the accuracy
	of the threshold prediction.
	
	\balance
	For the threshold attribution analysis in
	Section~\ref{sec:threshold_attribution},
	the discretized LLR distribution is decomposed
	by equally assigning its zero-bin mass to the
	incorrect and correct decision components.
	Let $p[j]=p^{(0)}[j]$ and define
	\begin{equation}
		\tau_j=
		\begin{cases}
			1, & j<0,\\
			1/2, & j=0,\\
			0, & j>0.
		\end{cases}
	\end{equation}
	The corresponding detection error probability
	and conditional distributions are given by
	\begin{align}
		e_h&=\sum_j\tau_jp[j],\\
		p^-[j]&=\frac{\tau_jp[j]}{e_h},\\
		p^+[j]&=\frac{(1-\tau_j)p[j]}{1-e_h},
	\end{align}
	provided that $0<e_h<1$.
	Both shares of the zero-bin mass remain at
	$z_0=0$, ensuring that
	\begin{equation}
		p[j]=e_hp^-[j]+(1-e_h)p^+[j].
	\end{equation}
	For each component subset $S$, the hybrid
	distributions are constructed at the two SNR
	endpoints before applying the interpolation
	in \eqref{eq:distribution_interpolation}.
	The same DE and threshold search procedures
	are then applied to all hybrid distributions.
	
	\subsection{Random Reference Gains}
	
	The preceding analysis is conditioned on the
	channel trajectory associated with a given
	vector of reference path gains.
	Let $\mu_{w,s,k}(\bm\alpha)$ denote the signed
	LLR distribution at modulation-symbol index $k$,
	averaged over its $N$ symbol positions for a
	given reference gain vector $\bm\alpha$.
	
	If $\bm\alpha$ is randomly generated once per
	codeword, the predicted average coded BER is
	given by
	\begin{equation}
		\overline P_{b,w}^{(T)}(R,s)
		=
		\E_{\bm\alpha}\left[
		\mathcal D_{R,T}\left(
		\frac{1}{K_{\mathrm s}}
		\sum_{k=0}^{K_{\mathrm s}-1}
		\mu_{w,s,k}(\bm\alpha)
		\right)
		\right],
	\end{equation}
	where $\mathcal D_{R,T}(\cdot)$ denotes the
	mapping from an input LLR distribution to the
	coded BER after $T$ decoding iterations.
	
	Random interleaving mixes the LLRs associated
	with different symbol positions and modulation
	times within a codeword, all of which share the
	same reference gain vector $\bm\alpha$.
	Since DE is a nonlinear distributional mapping,
	averaging the LLR distributions over channel
	realizations before applying DE generally differs
	from averaging the resulting coded BERs.
	
	Moreover, although a common phase rotation of
	all path gains leaves the Gram matrix unchanged,
	relative path phases generally affect its entries.
	All numerical experiments in this work are
	conditioned on fixed reference path gains.
	
	\subsection{Sample-Domain Consistency Check}
	
	To verify the consistency of the discrete-time
	channel model in \eqref{eq:effective} and
	\eqref{eq:phase_law}, we independently evaluate
	the noiseless received signals directly in the
	time domain.
	
	Let $\mathbf F_w^{\rm cp}$ denote the synthesis
	matrix obtained by prepending the last $L$ rows
	of $\mathbf F_w$ to itself.
	The noiseless received sample at
	$t_{k,n}=k(N+L)+L+n$ corresponding to the
	$m$-th column of the synthesis matrix is
	given by
	\begin{equation}
		[\mathbf Y_w(k)]_{n,m}
		=
		\sum_{p=0}^{P-1}
		\alpha_p
		e^{-\mathrm j2\pi\nu_p t_{k,n}/N}
		[\mathbf F_w^{\rm cp}]_{L+n-\ell_p,m}.
	\end{equation}
	
	Since $\mathbf F_w$ is unitary, demodulation
	preserves the column inner products of the
	noiseless received signal matrix.
	The resulting real Gram matrix therefore
	satisfies
	\begin{equation}
		\mathbf G_w(k)
		=
		\Real\{\mathbf Y_w^H(k)\mathbf Y_w(k)\}.
	\end{equation}
	
	We compare the Gram matrices obtained from
	the sample-domain construction and the
	effective channel model for both waveforms
	and the three channel profiles in Section~\ref{sec:results}.
	We evaluate each profile at modulation-symbol indices
	$k\in\{0,1,31,K_{\mathrm s}/2,K_{\mathrm s}-1\}$.
	The maximum absolute entrywise discrepancy
	over all considered cases is below
	$2\times10^{-13}$.
	This confirms the numerical consistency of the
	two channel representations, including the
	CP-induced time offset and the Doppler phase
	convention, independently of the detector
	and decoder implementations.
	
	\bibliographystyle{IEEEtran}
	\bibliography{bib/afdm_threshold_references}
\end{document}